\documentclass[aps,prx,twocolumn,10pt,groupedaddress,amsmath,amssymb,longbibliography,floatfix]{revtex4-2}
\usepackage{graphicx}
\usepackage{bm}
\usepackage{booktabs}
\usepackage{xcolor}
\usepackage[colorlinks=true,linkcolor=blue,citecolor=blue,urlcolor=blue]{hyperref}
\graphicspath{{figures/}}
\newcommand{\ket}[1]{\lvert #1\rangle}
\newcommand{\bra}[1]{\langle #1\rvert}
\newcommand{\braket}[2]{\langle #1\vert #2\rangle}

\newcommand{\Ha}{\mathrm{Ha}}
\newcommand{\mHa}{\mathrm{mHa}}

\newcommand{\AS}{\mathrm{AS}}
\newcommand{\cost}{\mathcal{C}_{1\mHa}}

\begin{document}

\title{Toward scalable quantum-classical auxiliary-field quantum Monte Carlo: The role of trial state quality}

\author{Yu-Ping Lin}
\author{Joshua J. Goings}
\author{Evgeny Epifanovsky}
\author{Martin Roetteler}
\author{Luning Zhao}
\affiliation{IonQ, Inc., College Park, Maryland 20740, USA}
\author{Arseny Kovyrshin}
\author{Lars Tornberg}
\author{Anders Broo}
\affiliation{Predictive Science, Digital and Automation, Pharmaceutical Sciences, R\&D, AstraZeneca, Pepparedsleden 1, M\"olndal SE-431 83, Sweden}

\date{\today}

\begin{abstract}
The quantum-classical auxiliary-field quantum Monte Carlo method (QC-AFQMC) combines the advantages of quantum-computer-generated trial states with the capacity of classical phaseless AFQMC for treating strongly correlated electronic problems. With high-quality trial states prepared on a quantum computer within a selected active space, classical postprocessing efficiently approaches the full-space ground state through stochastic imaginary-time evolution. Recent developments have significantly reduced per-step costs in classical postprocessing. However, repeating these evaluations throughout a long imaginary-time propagation can still be expensive. In this work, we investigate how improving the quality of trial states reduces the number of steps in classical propagation in AFQMC. Using hydrogen chains with various sizes and correlation strengths, we find that increasing the trial state quality generally improves the AFQMC energy accuracy and lowers the estimated length of imaginary-time propagation for a target statistical uncertainty. In particular,  rapid cost reduction occurs in the high-quality regime, where the trial state has close-to-unity overlap with the ground state within the selected active space. Our benchmark suggests that QC-AFQMC with high-quality trial states, potentially prepared on quantum computers, is a promising approach to scalable, high-accuracy computations of large, strongly correlated systems.
\end{abstract}

\maketitle

\section{Introduction}
\label{sec:introduction}

Quantum chemistry has been one of the most promising application fields of frontier quantum computing \cite{cao19_10856,bauer20_12685,mcardle20_015003}. The particular interest lies in modeling and solving strongly correlated electronic problems, where accurate computations can support applications in drug development \cite{kovy2025}, catalyst design, superconductivity, and battery materials \cite{Holzmann22_7001,reiher17_7555,Troyer21_033055,keimer15_179,Delgado2022,Rubin2023}. While these problems can be prohibitively expensive for classical state-of-the-art methods, quantum algorithms have been proposed to offer accurate solutions with advantageous resource scaling. Fault-tolerant quantum algorithms, such as quantum phase estimation, offer a fully quantum approach to efficient and accurate energy evaluation \cite{abrams99_5162,aspuru05_5741,reiher17_7555,Babbush21_030305}. However, their circuit depths and error-correction overhead remain demanding for near-term quantum computers. Meanwhile, variational quantum algorithms combine shorter quantum circuits with classical optimization \cite{peruzzo14_4213,Gambetta17_23879,cerezo21_625,Aspuru-Guzik22_015004} in hybrid quantum-classical loops. Although the lower demand of quantum resources are suitable for near-term quantum computers, difficult optimization landscapes, measurement costs, and hardware noises limit their practical scalability \cite{mcclean18_4812,gonthier22_033154,Huang24_043063}.

An alternative approach utilizes high-precision quantum state preparation to guide high-performance classical computational methods. In particular, the quantum-classical auxiliary-field quantum Monte Carlo method (QC-AFQMC) offers a promising route to solving strongly correlated electronic problems \cite{Huggins22_416,Zhao26_033061}. Its central idea is to use quantum hardware to provide high-quality correlated trial states that are difficult to obtain and represent classically, while employing classical phaseless AFQMC to approach the ground state through stochastic imaginary time evolution. This division of computational tasks is particularly appealing for large strongly correlated systems, where accurate classical trial state preparation is prohibitively expensive. However, quantum trial state preparation does not make the hybrid calculation inexpensive by itself. In classical postprocessing,  AFQMC propagation repeatedly uses trial state information to evaluate overlaps, force biases, and local energies for an ensemble of walkers. Reducing this propagation cost is, therefore, essential to the practical scalability of QC-AFQMC.

Among the recent advances of QC-AFQMC have been significant algorithmic improvements for efficient classical postprocessing. The first demonstration of QC-AFQMC used Clifford-shadow data of quantum trial states to guide the propagation of AFQMC and reduce energy bias \cite{Huggins22_416}. However, the evaluations scaled exponentially with system size in this formalism. Matchgate-shadow formalism reduced the exponential scaling of dominant evaluations to polynomial-time \(\tilde{\mathcal{O}}(N^{8.5})\) for \(N\) spin orbitals \cite{Zhao21_110504,Wan23_629}, with logarithmic factors omitted. Despite this scaling reduction, the classical runtime was still substantial, even for small molecules \cite{Huang24_043063, Kiser24_033022}. Later work further reduced the dominant evaluation scaling to \(\tilde{\mathcal{O}}(N^{5.5})\) and demonstrated a GPU-accelerated implementation of the approach on industrially relevant problems \cite{Zhao26_033061}. More recent algorithmic advances led to \(\tilde{\mathcal{O}}(N^{4.5})\) dominant scaling \cite{Nappi26_19239}, while the development of orbital-rotation-shadow protocol \cite{Zhao26_03103} offered \(\tilde{\mathcal{O}}(N N_e^3)\) scaling with \(N_e\) electrons. Alternatively, neural quantum states that learn from shadow data are able to replace shadow-based postprocessing with remarkable speedup \cite{Provazza26_08129,Jiang26_08151}. These developments have collectively advanced the applicability of QC-AFQMC to larger and scientifically relevant electronic structure problems.

Alongside these algorithmic improvements, there exists a complementary question, namely whether desired accuracy can be achieved under shorter imaginary-time propagation via fewer time steps. Because each step involves repeated computations, fewer steps reduce the classical postprocessing costs by a savings factor. Our hypothesis is that the quality of the trial state plays an important role in enabling shorter propagation time in phaseless AFQMC. The method propagates Slater-determinant walkers under stochastic auxiliary fields, which are guided by a trial state to control the fluctuations and the fermion phase problem \cite{Zhang03_136401,Motta18_e1364,Lee22_7024}. If the trial state is the exact ground state, the estimated energy matches the exact ground-state value for every walker, leading to zero bias without statistical uncertainty \cite{Umrigar15_164105}. Meanwhile, an approximate trial state introduces a systematic phaseless bias and statistical error in energy estimation. Therefore, improving the trial state quality can be expected to benefit both energy accuracy and sampling efficiency, thereby shortening the required propagation for energy estimation. Accurate trial states have been used to improve free-projection AFQMC \cite{Mahajan21_4786}, and selected configuration-interaction (CI) and matrix-product-state (MPS)
approaches have led to improvements in phaseless AFQMC \cite{Mahajan22_174111,Jiang25_013038}. Quantum state preparation benchmarks have also studied how trial state fidelity relates to AFQMC energy accuracy \cite{Rofougaran26_02056}.

Practical applications of the QC-AFQMC method typically include the use of a compact active-space trial state. By focusing on the most relevant orbitals for correlations, quantum trial state preparation gathers the most important ground-state information within a manageable quantum resource budget. Meanwhile,  walkers still propagate in the full orbital space in classical postprocessing, which recovers electron correlation beyond the active space. Thus, the use of active space for quantum trial state preparation further enables QC-AFQMC to scale to larger molecular systems. However, even an accurate trial state within an active space can be distant from the exact full-space ground state, potentially leading to significant added sampling cost in QC-AFQMC. Therefore, it is important to understand how both the quality of the trial state and size of the active space affect the required sampling cost in AFQMC.

In this work, we address this question by applying classical phaseless AFQMC to a benchmark system of hydrogen chains of different lengths and interatomic spacings. This captures both the scalability of AFQMC performance  with system size and the effects of increasing correlation strength. By systematically varying trial state quality, we establish the overall trend of AFQMC energy accuracy and estimated sampling cost for desired statistical accuracy. Benchmarks showing a strong trend toward the reduction of error  and sampling cost will corroborate that QC-AFQMC is suitable for scalable computations of large strongly correlated systems, provided that sufficiently high-quality trial states can be practically prepared and sampled on a quantum computer.

This paper is organized as follows. In Section \ref{sec:afqmc-formalism}, we review how the trial state controls phaseless AFQMC and relate its quality to the classical postprocessing cost in QC-AFQMC. Section \ref{sec:benchmark-design} introduces the hydrogen-chain benchmark systems, DMRG reference computations, trial state construction, and setup of AFQMC. Section \ref{sec:results} presents the energy and sampling-cost results, their overall dependence on trial state quality, and the classical resource comparison. Section \ref{sec:discussion_and_conclusion} discusses the implications for scalability and quantum trial state preparation in QC-AFQMC, followed by a brief conclusion.

\section{Theory and Benchmarking Methods}
\label{sec:afqmc-formalism}

\subsection{Concept of AFQMC}

AFQMC is an electronic-structure method that uses imaginary time evolution to estimate the ground state \(\ket{\Psi_0}\) \cite{Zhang97_7464,Zhang03_136401,Motta18_e1364,Lee22_7024}. Given an initial state \(\ket{\Psi_\mathrm{init}}\) having a nonzero overlap with the ground state, normalized imaginary time evolution under the Hamiltonian \(H\)
\begin{equation}
 \ket{\Psi(\tau)}=
 \frac{e^{-\tau H}\ket{\Psi_{\mathrm{init}}}}
 {\left\|e^{-\tau H}\ket{\Psi_{\mathrm{init}}}\right\|}
 \label{eq:imaginary-time-projection}
\end{equation}
brings the time-evolving state \(\ket{\Psi(\tau)}\) toward the ground state \(\ket{\Psi_0}\). A linear combination of \(N_\mathrm{walkers}\) Slater determinants \(\{\ket{\phi_i(\tau)}\}\), also known as the walkers, represents the time-evolving state \(\ket{\Psi(\tau)}\)
\begin{equation}
    \ket{\Psi(\tau)} = \sum_i a_i(\tau) \ket{\phi_i(\tau)}
\end{equation}
with amplitudes \(a_i(\tau)\). The Hamiltonian takes the form
\begin{equation}
    H = v_0 - \frac{1}{2}\sum_\gamma v_\gamma^2.
\end{equation}
Here \(v_0 = \sum_{pq}h_{pq}a_p^\dagger a_q\) is the one-body term with fermionic annihilation (creation) operators \(a_p^{(\dagger)}\) in spatial orbitals \(p\), and \(v_\gamma = i\sum_{pq}L^\gamma_{pq}a_p^\dagger a_q\) are the one-body operators constructed from the Cholesky vectors of the two-body term. We decompose the imaginary time
evolution \(e^{-\tau H}=(e^{-\Delta\tau H})^{N_\tau}\) into discrete time steps \(\Delta\tau = \tau / N_\tau\).
Each short-time propagation is then characterized by random auxiliary fields \(\mathbf{x}\) introduced through Hubbard--Stratonovich transformation
\begin{equation}
 e^{-\Delta\tau H}
 \simeq\int d\mathbf{x}\,p(\mathbf{x})B(\mathbf{x}),
 \label{eq:hubbard-stratonovich}
\end{equation}
where $p(\mathbf{x}) \propto \exp(-|\mathbf{x}|^2 / 2)$ is a normal distribution of auxiliary fields and
\begin{equation}
 B(\mathbf{x}) = e^{-\frac{\Delta\tau}{2}v_0}
 e^{\sqrt{\Delta\tau}\sum_\gamma x_\gamma v_\gamma}
 e^{-\frac{\Delta\tau}{2}v_0}
\end{equation}
is a product of one-body propagators. Since the random auxiliary fields \(\mathbf{x}\) control the propagation, imaginary time evolution is represented by the stochastic trajectories of the walkers in AFQMC.

\subsection{Role of trial state in phaseless AFQMC}

In practice, imaginary-time propagation in AFQMC is subject to statistical fluctuations in energy and the notorious phase problem \cite{Zhang97_7464,Zhang03_136401}. Since walker propagation is stochastic and generally complex-valued,  the resulting phase fluctuations can lead to exponential decay of the signal-to-noise ratio \cite{Troyer05_170201,Zhang03_136401}. To resolve this numerical instability, practical AFQMC propagation is often guided by a trial state \(\ket{\Psi_T}\). Here we introduce how the trial state is utilized in the phaseless formalism of AFQMC.

We rewrite the time-evolving state as \cite{Motta18_e1364}
\begin{equation}
    \ket{\Psi(\tau)} = \sum_i w_i(\tau) \frac{\ket{\phi_i(\tau)}}{\braket{\Psi_T}{\phi_i(\tau)}},
\end{equation}
where the walkers are normalized by their overlaps with the trial state and assigned weights \(w_i(\tau)\). At each time step \(\tau_n = n \Delta\tau\), unconstrained propagation is controlled by the auxiliary field \(\mathbf{x}_{in}\)
\begin{equation}
    \begin{aligned}
        \ket{\phi_i(\tau_{n+1})} &= B(\mathbf{x}_{in})\ket{\phi_i(\tau_n)}, \\
        w_i(\tau_{n+1}) &= \frac{\braket{\Psi_T}{\phi_i(\tau_{n+1})}}{\braket{\Psi_T}{\phi_i(\tau_n)}} w_i(\tau_n).
    \end{aligned}
\end{equation}
The leading-order fluctuations in the walker weights can be suppressed by importance sampling \cite{Zhang03_136401,Zhao26_033061}, which modifies the walker propagation \(B(\mathbf{x}_i - \bar{\mathbf{x}}_i)\) and the weight propagation
\begin{equation}
 I_i(\tau)=
 \frac{\braket{\Psi_T}{B(\mathbf{x}_i - \bar{\mathbf{x}}_i)|\phi_i(\tau)}}{\braket{\Psi_T}{\phi_i(\tau)}}
 e^{\mathbf{x}_i\cdot\bar{\mathbf{x}}_i-\bar{\mathbf{x}}_i\cdot\bar{\mathbf{x}}_i/2}
 \label{eq:importance-factor}
\end{equation}
by shifting the auxiliary field \(\mathbf{x}_i\) with a force bias
\begin{equation}
 \bar x_{i\gamma} = -\sqrt{\Delta\tau} \frac{\bra{\Psi_T}v_\gamma\ket{\phi_i(\tau)}}
      {\braket{\Psi_T}{\phi_i(\tau)}}.
 \label{eq:force-bias}
\end{equation}
Note that we have omitted mean-field background subtraction for brevity. Meanwhile, the phaseless approximation further constrains the phases of the weight propagation \cite{Zhang03_136401}
\begin{equation}
    I^\text{ph}_i(\tau) = e^{-\Delta\tau \operatorname{Re}(E_{\mathrm{hyb},i}(\tau))} \max\{0,\cos\Delta\theta_i\}.
    \label{eq:phaseless-weight-factor}
\end{equation}
Here the hybrid energy
\begin{equation}
    E_{\mathrm{hyb},i}(\tau) = -\frac{\ln I_i(\tau)}{\Delta\tau}
\end{equation}
gives the phaseless amplitude of propagation, while the contribution from the phase change
\begin{equation}
    \Delta\theta_i =\arg\left(\frac{\bra{\Psi_T}B(\mathbf{x}_i - \bar{\mathbf{x}}_i)\ket{\phi_i(\tau)}}{\braket{\Psi_T}{\phi_i(\tau)}}\right)
\end{equation}
is constrained by the trial state. With both importance sampling and phaseless approximation, phaseless AFQMC propagation takes the form
\begin{equation}
    \begin{aligned}
        \ket{\phi_i(\tau_{n+1})} &= B(\mathbf{x}_{in} - \bar{\mathbf{x}}_{in}) \ket{\phi_i(\tau_n)}, \\
        w_i(\tau_{n+1}) &= I^\text{ph}_i(\tau_{n+1}) w_i(\tau_n).
    \end{aligned}
\end{equation}

The ground-state energy is measured along the propagation by a weighted sum over the walker population, known as the mixed estimation of population energy
\begin{equation}
    E(\tau) = \frac{\sum_i w_i(\tau)\operatorname{Re}(E_L(\phi_i(\tau)))}{\sum_i w_i(\tau)}.
    \label{eq:mixed_energy_estimator}
\end{equation}
The energy estimation for each walker is referred to as the local energy
\begin{equation}
    E_L(\phi) = \frac{\bra{\Psi_T}H\ket{\phi}}{\braket{\Psi_T}{\phi}}.
    \label{eq:local-energy}
\end{equation}
Note that this energy estimation is also controlled by the trial state \(\ket{\Psi_T}\). Under time evolution, walker population initially goes through an equilibration stage, where the population energy \(E(\tau)\) decreases rapidly toward the ground-state value. After equilibration, the population energy reaches a plateau with fluctuations. An estimate of the ground-state energy is computed by averaging the population energy over a time period in this plateau stage.

\subsection{Impact of trial state quality on AFQMC performance}

The usage of a trial state in AFQMC suppresses energy fluctuations and mitigates the phase problem, thus improving the numerical stability of property predictions. The quality of the trial state can affect both the accuracy and required sampling cost of AFQMC. To understand this, consider a trial state $\ket{\Psi_T}$ that matches the exact full-space ground state  \(\ket{\Psi_T} = \ket{\Psi_0}\). Then, the ground state condition $\bra{\Psi_T}H = E_0\bra{\Psi_T}$ implies that the local energy measures the exact ground-state energy $E_L(\phi)=E_0$ for every walker with nonzero trial state overlap \(\braket{\Psi_T}{\phi}\). The imaginary time propagation of AFQMC will converge instantly and the mixed energy estimator (\ref{eq:mixed_energy_estimator}) will yield the exact ground state energy \(E_0\). In this extreme case, one can use a single walker and one mixed energy evaluation.

However, in practice, we generally do not have access to the exact ground state. With an approximate trial state, one employs an ensemble of walkers and propagates them for a certain number of steps to compute the equilibrated energy. In order to quantify the overall cost, we assume that $N_\mathrm{walkers}$ walkers are used and propagated for $N_\mathrm{block}$ blocks with $N_\mathrm{steps/block}$ steps per block. Energy values are computed periodically at the end of each block, and their average gives the final estimated energy. The statistical uncertainty in the estimated energy has an asymptotic form of standard error
\begin{equation}
    \epsilon = \frac{c(\Psi_T)}{\sqrt{N_\mathrm{block}N_\mathrm{walkers}}}.
    \label{eq:asymptotic-standard-error}
\end{equation}
Here \(c(\Psi_T)\) is a coefficient that depends on the trial state. It approaches zero as the trial state approaches the exact ground state. Meanwhile, one can imagine a poor trial state will result in a large \(c(\Psi_T)\).  To reach a desired statistical uncertainty $\epsilon$, we need a large enough sample of local energy
\begin{equation}
    N_\mathrm{block} N_\mathrm{walkers} \geq \left(\frac{c(\Psi_T)}{\epsilon}\right)^2.
\end{equation}
Note that the related AFQMC cost can be quantified by the total number of steps for all walkers to propagate through, which we define as the walker-step
\begin{equation}
    \mathcal{C}_\epsilon = N_\mathrm{ws} = N_\mathrm{block} N_\mathrm{steps/block} N_\mathrm{walkers}.
\end{equation}
Therefore, an AFQMC computation with cost
\begin{equation}
    N_\mathrm{ws} = \left(\frac{c(\Psi_T)}{\epsilon}\right)^2 N_\mathrm{steps/block}
    \label{eq:walker-step-cost}
\end{equation}
is needed to reach statistical uncertainty $\epsilon$. Note that the vanishing statistical uncertainty $\epsilon \rightarrow 0$ in the large-sample limit \(N_\mathrm{ws} \rightarrow \infty\) does not imply an unbiased energy estimation $E_\mathrm{asymp}$.  The difference $\delta=E_\mathrm{asymp}-E_0$ between the AFQMC energy and the exact ground-state energy is the bias introduced by an approximate trial state, which vanishes only in the limit where the trial state matches the exact ground state.

From the analysis of statistical uncertainty and systematic bias, it is conceivable that the quality of the trial state has critical impact on the performance of AFQMC. A trial state closer to the exact ground state can offer two benefits: first, a lower sampling cost of AFQMC from smaller $c(\Psi_T)$; and second, a reduced energy bias $\delta$. In other words, a better trial state allows one to achieve the correct solution faster.

\subsection{Scope of this Work}

Although AFQMC converges instantly with a single walker with the exact trial state, in practice, it is almost impossible to prepare such a state, even with quantum computers. This is because even for a medium sized molecule, there could be hundreds of orbitals in a large basis. Preparing the exact ground state of such a system could take tens of thousands of logical qubits and a fully fault tolerant quantum computer~\cite{Berry25_020327}. 

A more realistic scenario is to prepare a highly accurate trial state in an active space. The active space is much smaller than the full space, but when properly selected, it can capture the dominant static electron correlation. One can use the active space wave function as the trial state while freezing the rest of the orbitals at the Hartree-Fock (HF) level. The overall wave function becomes 
\begin{equation}
    \label{eq:overall_wfn}
    \ket{\Psi_T}=\ket{\Xi_c}\otimes\ket{\Psi_{T,a}}\otimes\ket{0_v},
\end{equation}
where $\ket{\Psi_{T,a}}$ is the trial state within the active space, $\ket{\Xi_c}$ is a Slater determinant containing all frozen occupied orbitals, and $\ket{0_v}$ is the vacuum state in the space of virtual orbitals. By doing so, one is able to capture both static and dynamic correlations in the system. 

However, one can observe that no matter how accurate the trial state $\ket{\Psi_{T,a}}$ is, the overall wave function (\ref{eq:overall_wfn}) is different from the exact ground state due to the frozen core and virtual orbital approximation outside the active space. It is then unclear whether improving the active space trial state $\ket{\Psi_{T,a}}$ can lead to a reduction in the coefficient $c(\Psi_T)$ of statistical uncertainty. Although improving the quality of  $\ket{\Psi_{T,a}}$ brings the overall wave function \(\ket{\Psi_T}\) closer to the exact ground state \(\ket{\Psi_0}\), there is no guarantee that such an improvement translates directly to a reduction in $c(\Psi_T)$. 

In this work, we aim to provide some insights to such a question. We will prepare active space trial states $\ket{\Psi_{T,a}}$ with different qualities and measure the corresponding AFQMC cost, which we define as the cost of AFQMC to achieve 1 mHa of statistical uncertainty in energy
\begin{equation}
    \cost = N_{\mathrm{ws}}^{\mathrm{ret}}\left[\frac{\epsilon(N_\mathrm{ret})}{10^{-3}~\text{Ha}}\right]^2.
 \label{eq:estimated-cost-1mha}
\end{equation}
Here \(N_{\mathrm{ws}}^{\mathrm{ret}} = N_{\mathrm{ret}}N_{\mathrm{steps/block}}N_{\mathrm{walkers}}\) is the total number of walker-step retained in energy estimation with standard error \(\epsilon(N_\mathrm{ret})\), where \(N_\mathrm{ret}\) is the number of retained blocks. Note that \(N_\mathrm{ret}\) differs from the total number of blocks in the whole AFQMC propagation, where the initial blocks are recognized as the initial equilibration phase and excluded from \(N_\mathrm{ret}\). Interested readers could find more details regarding this cost estimator in Appendix \ref{app:afqmc-statistical-analysis}.

Improving the trial state quality benefits both classical AFQMC and QC-AFQMC. However, as we will show later, classical trial states have practical limitations and a quantum computer can potentially offer greater amount of flexibility in trial state preparation. A quantum computer can prepare the trial states that are beyond the reach of classical computers. By offloading more work to the quantum computer, we can reduce the classical postprocessing cost.

\section{Benchmark design}
\label{sec:benchmark-design}

\subsection{Motivation}

To understand how accurate active space trial states can enhance the classical AFQMC / QC-AFQMC performance, we benchmark the cost $\cost$, as defined in Eq.\,\eqref{eq:estimated-cost-1mha}, using trial states of systematically increasing quality. Since this question only concerns the classical postprocessing cost, we use the classical phaseless AFQMC to perform the benchmark. We prepare trial states of different qualities in active spaces of different sizes, use them to run AFQMC, and quantify both computational cost and the accuracy in the energy prediction. This benchmark aims at providing insights into the amount of efficiency gain one can expect by improving the trial state quality in an active space. We address the following question: with a future quantum computer that is able to prepare arbitrarily accurate trial states in an active space, will we see a cost reduction in the classical postprocessing of QC-AFQMC? If so, how much reduction can we expect?

\subsection{Systems of Choice}
\label{sec:hydrogen-chains}

We choose linear uniformly spaced  hydrogen chains H$_n$ as our benchmark system. This system is chosen for two reasons: first, active spaces can be easily defined; and second, one can obtain highly accurate classical references with DMRG. We use the cc-pVDZ basis set \cite{Dunning89_1007}, leading to $5n$ spatial orbitals for H\(_n\). To understand the effect of increasing system size, we conduct the analysis for systems of increasing size, with \(n = 6, 12, 16, 20\). Meanwhile, we investigate the effect of varying electron correlation strength by considering two different spacings, $R=1.4$ and $2.0$~\AA. In hydrogen chains, increasing the spacing strengthens static correlations, leading to near-degenerate configurations and pronounced multireference character \cite{Motta20_031058}. Here the $1.4$~\AA\ chains represent a weakly to moderately correlated regime, whereas the $2.0$~\AA\ chains exhibit strong correlation regime. By considering the same family of systems across different sizes and correlation strengths, our study investigates the scalability of AFQMC for larger and more strongly correlated systems.

While trial state is prepared within a selected active space, AFQMC propagation is performed in the \(5n\)-orbital full space (Table~\ref{tab:hydrogen-chain-spaces}). An active space (AS) $(n,m)$ contains all $n$ electrons in the lowest $m$ spatial orbitals. The remaining virtual orbitals are unoccupied in the trial state but remain available to the AFQMC walkers. We select the active spaces $(n,m)$ with \(m = kn\) for integer \(k = 1, 2, \dots, 5\). An upper limit of \(m \leq 30\) orbitals is imposed to keep the computational cost manageable.

\begin{table}[t]
\caption{Orbital spaces of hydrogen chains. For each system, we present the sizes of the full and active spaces used in this benchmark. The largest completed full-space DMRG bond dimensions are also presented, where the last two columns refer to the spacings $1.4$ and $2.0$~\AA, respectively.}
\label{tab:hydrogen-chain-spaces}
\begin{ruledtabular}
\begin{tabular}{ccccc}
System & Full space & Active spaces $m$ & $D_{\max}^{1.4}$ & $D_{\max}^{2.0}$ \\
H$_6$ & 30 & 6, 12, 18, 24, 30 & 200 & 200 \\
H$_{12}$ & 60 & 12, 24 & 900 & 1500 \\
H$_{16}$ & 80 & 16 & 1900 & 3900 \\
H$_{20}$ & 100 & 20 & 2800 & 2900
\end{tabular}
\end{ruledtabular}
\end{table}

\subsection{Classical References}
\label{sec:dmrg-reference}

DMRG is a classical method for modeling ground states in strongly correlated systems \cite{White92_2863}. It is especially effective in 1D systems and can provide close-to-exact results with polynomial cost scaling in system size. In this benchmark, DMRG serves two purposes. First, we run DMRG in the full orbital space to provide reference energies for AFQMC, as well as representative resource requirements of the state-of-art classical methods. Second, we also perform DMRG calculations within the active space to obtain the active-space ground-state wave function in the form of matrix product state (MPS). We then construct trial states of varying quality from these MPS states. The block2 library \cite{Zhai23_234801} is used for DMRG computations.

In DMRG, bond dimension $D$ controls the amount of approximation. A low bond dimension causes the simulation to run quicker while becoming less accurate. Accuracy can be improved by raising the bond dimension with increasing cost. In this work, we follow the standard practice of DMRG: perform the computation up to a maximal bond dimension \(D_{\max}\), then extrapolate the energy to the infinite-\(D\) limit \(E_\infty = E(D \rightarrow \infty)\) \cite{Zhai26_04621}. This extrapolation has been routinely done in DMRG literature \cite{Chan02_4462,Hachmann06_144101,Wouters14_272,Zhai26_04621}. For the full orbital space DMRG, we present the energy $E(D_{\max})$ of the maximal bond dimension \(D_{\max}\) in our computation, as well as an estimated $E_\infty$ obtained under large-\(D\) extrapolation. The active-space ground-state reference is taken from MPS obtained at the maximal bond dimension \(D_{\max}\). Appendix~\ref{app:dmrg-calculations} provides the details of the computational setup, convergence criteria, and extrapolation procedure for our DMRG calculations.

\subsection{Trial State Construction}
\label{sec:trial state-hierarchies}

Within a selected active space, we use the MPS from DMRG as an approximate reference of the exact ground state $\ket{\Psi_{\AS}}$. We then turn the MPS into a series of multi-Slater determinant (MSD) states,  which we refer to as MPS configuration interaction method (MPSCI). A MSD state is
\begin{equation}
 \ket{\Psi_T} = \sum_I c_I\ket{I},
 \label{eq:msd-expansion}
\end{equation}
where $\ket{I}$ is the $I$-th determinant with coefficient $c_I$. The quality of this trial state can be measured by the squared overlap with the MPS reference state
\begin{equation}
 q=\left|\braket{\Psi_T}{\Psi_{\AS}}\right|^2.
 \label{eq:trial state-quality}
\end{equation}
The exact representation of a MPS in the MSD form requires a number of determinants that generally scales exponentially with the number of active orbitals. Therefore, a truncation of the determinant sum \eqref{eq:msd-expansion} becomes necessary. To this end, we extract the Slater determinants \(\ket{I}\) with the largest coefficients \(|c_I|\) from the MPS, which are ranked from large to small absolute value of coefficients $|c_I|^2$. To achieve a trial state quality target \(q_t\), we retain a subset $S_q$ of the largest coefficients \(|c_I|^2\) with a total CI weight \(W_q = \sum_{I \in S_q} |c_I|^2 = q \gtrsim q_t\). This yields a trial state after normalization
\begin{equation}
 \ket{\Psi_T^q}=\frac{1}{\sqrt{W_q}}\sum_{I\in S_q}c_I\ket{I}.
 \label{eq:normalized-mpsci-trial}
\end{equation}

For each active space in each system, we construct a hierarchy of MPSCI trial states with quality increments \(\Delta q_t = 0.05\) up to \(q_t = 0.99\) to benchmark the AFQMC performance as trial state quality improves. The single-determinant HF trial state is included for comparison. A cap of 20,000 determinants is imposed to keep the computational cost manageable. Note that due to this cap, the maximal target quality $q_t=0.99$ will not be always achievable, especially in large strongly correlated systems where the number of determinants is much larger than 20,000 if $q_t=0.99$ is enforced. This limitation corresponds to the exponential bottleneck of classical trial state preparation, which could be resolved by quantum trial state preparation in QC-AFQMC. Appendix~\ref{app:mpsci-trial-construction} describes the coefficient search, orbital and sign conventions, and selection of the intermediate states.

Increasing the trial state quality \(q\) improves the representation of the MPS reference state within a fixed active space. Meanwhile, enlarging the active space improves the representation toward the full space ground state. Therefore, the same trial state quality $q$ in different active spaces does not imply the same accuracy relative to the full space ground state. This distinction allows us to isolate the effects of truncation within each active space from those of active-space selection, thereby establishing a more complete understanding of how improving trial state quality enhances the AFQMC performance.

\subsection{AFQMC Setup}
\label{sec:afqmc-setup-and-cost}

We perform the classical phaseless AFQMC computation with MSD trial states using ipie \cite{Mahajan22_174111,Malone23_109}. All production runs use a time step $\Delta\tau=0.005\,\Ha^{-1}$,
$N_{\mathrm{walkers}}=1280$ walkers, and $N_\mathrm{block} = 200$ blocks with
$N_{\mathrm{steps/block}}=25$ time steps per block. Walker stabilization
and population control are performed every five steps, and the threshold for Cholesky decomposition is $10^{-5}$. These settings are used for all calculations without further optimization. The first $50$ blocks are recognized as initial equilibration and discarded from the energy estimation. After  equilibration stage, we retain the entire remaining time series for energy estimation. The final energy and standard error $\epsilon$ are computed with ipie's autocorrelation-based reblocking approach.

\section{Results}
\label{sec:results}

\subsection{Accuracy and Cost Benchmark}

\begin{figure*}[t]
\includegraphics[width=\textwidth]{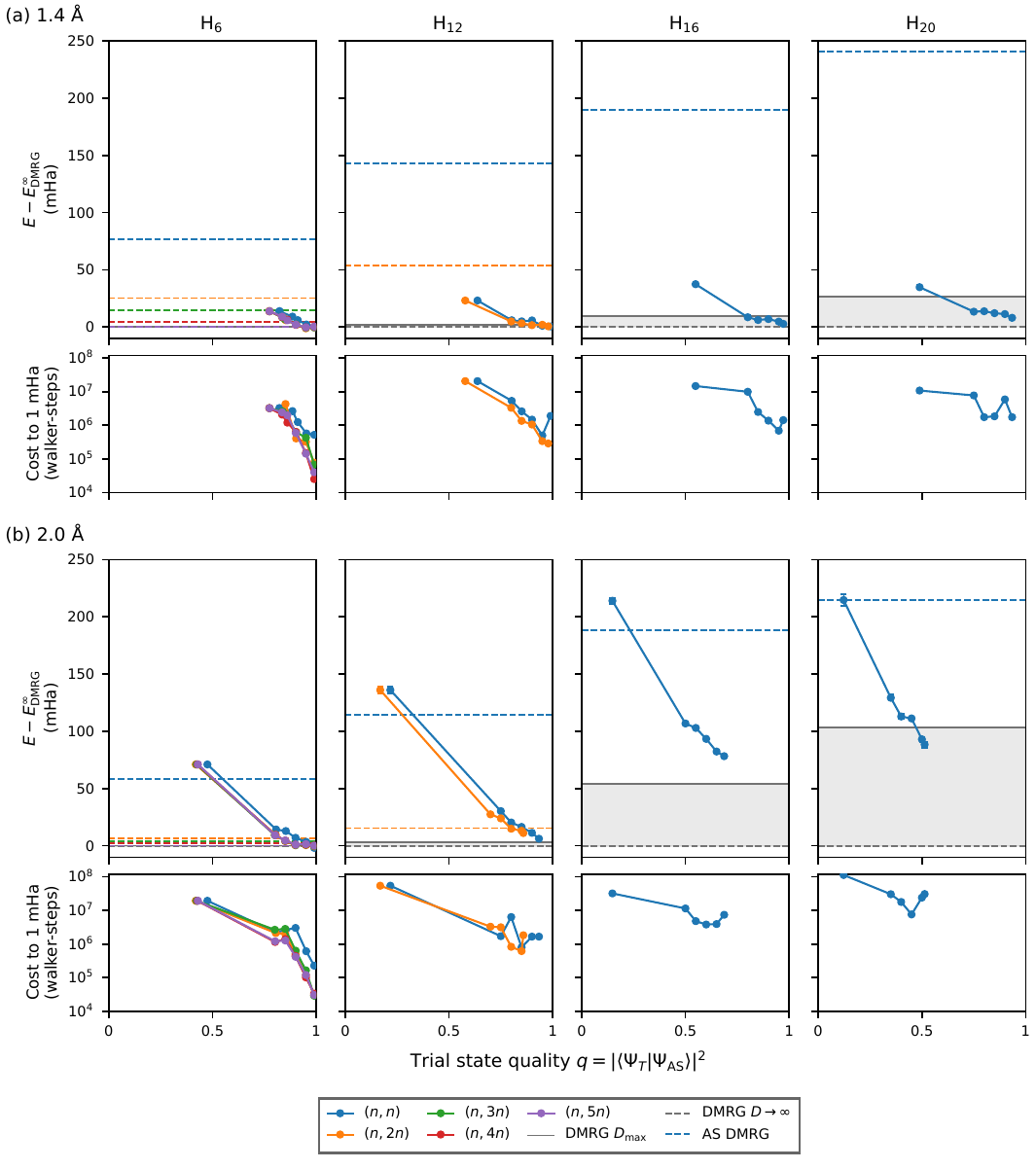}
\caption{MPSCI-AFQMC results of hydrogen chains at (a) 1.4~\AA\ and (b) 2.0~\AA\ spacings. The columns correspond to H$_6$, H$_{12}$,
H$_{16}$, and H$_{20}$. In both panels (a) and (b), the top row presents the AFQMC energies with one-standard-error bars relative to the full-space DMRG reference (note that due to the scale of the vertical axis, the error bars in panel (b) are too small to be visible). The bottom row shows the estimated walker-step cost of achieving a $1$~mHa standard error. For the DMRG reference, the largest-$D$ and extrapolated energies are both presented. The gray interval reflects the remaining sensitivity of the full-space DMRG energy to extrapolation. The active-space (AS) DMRG energies are included to illustrate correlation energy recovery by AFQMC.}
\label{fig:afqmc-results}
\end{figure*}

We first discuss the AFQMC results on hydrogen chains at $1.4$~\AA\ spacing, that is the weakly correlated regime. Fig.~\ref{fig:afqmc-results}(a) depicts the AFQMC energy and estimated cost as the trial state approaches the active-space DMRG reference for active spaces of different sizes. The starting trial state is the HF determinant, represented by the leftmost points in Fig.~\ref{fig:afqmc-results}. Because the systems are not strongly correlated, the HF trial states generally have a reasonable quality \(q > 0.5\) even for the largest systems, and can be as high as \(q \approx 0.8\) for H$_6$. Increasing the trial state quality generally brings the energy closer to the extrapolated reference of full-space DMRG. For H$_6$ and H$_{12}$, the energy error versus the DMRG reference drops quickly as the trial state improves from the HF state. Plateaus occur once $q$ gets closer to 1, where the energy has converged to the reference value. Meanwhile, the cost to 1~mHa statistical uncertainty also shows significant decrease with increasing  \(q\). Interestingly, the cost decrease becomes more substantial as the $q$ gets closer to 1. On the other hand, enlarging the active space allows the trial state to get closer to the full-space ground state. As expected, this improvement leads to faster energy and cost convergence.

For the larger systems H$_{16}$ and H$_{20}$, the 20,000-determinant cap limits access to the high-quality regime for the trial states. The highest-quality MSD trial state has a lower $q$ value compared to H$_6$ and H$_{12}$, and one needs to go beyond the 20,000-determinant cap to reach higher $q$. Nevertheless, both systems still show substantial improvements in energy accuracy and estimated cost in the accessible high-quality regime. In particular, for H$_{20}$, going from the HF state to the MSD trial state with 20,000 determinants, we observe an order of magnitude of cost reduction and 77\% of error reduction in energy. Even though we can only improve the trial state quality within the active space for these large systems, we still see a substantial amount of cost reduction.

It can be observed that the estimated cost reduction with respect to the trial state quality \(q\) is not monotonic with seemingly random fluctuations, especially for larger systems. This nonuniversal feature may originate from a few possible sources. First, increasing trial state quality \(q\) in an active space may not correspond to monotonic increase of its quality in full space. Since the active-space ground state \(\ket{\Psi_\AS}\) is generally different from the full-space ground state \(\ket{\Psi_0}\), a trial state closer to the former \(\ket{\Psi_\AS}\) is not necessarily closer to the latter \(\ket{\Psi_0}\). Second, the trial state quality \(q\) does not fully characterize the phase-structure alignment with the ground state, which is the most important uncertainty control in AFQMC. For  trial states with the same quality \(q\), different phase-structure alignments with the ground state \(\ket{\Psi_0}\) can lead to variation in estimation uncertainty. This variation may also serve as a possible source of nonuniversal trend in our experiment. Third, the estimated cost in Eq.~\eqref{eq:estimated-cost-1mha} quantifies the sampling needed to reach the $1$~mHa statistical uncertainty, which is based on the assumption of the asymptotic error scaling (\ref{eq:asymptotic-standard-error}). Since the estimation only uses the standard error of the whole retained time series, it does not take into account the trajectory details of the actual AFQMC propagation. Under stochastic evolution, the evolution of statistical uncertainty in each finite AFQMC propagation manifests details that can differ from the asymptotic error scaling (\ref{eq:asymptotic-standard-error}). Correspondingly, the cost estimation (\ref{eq:estimated-cost-1mha}) may differ from the actual first time at which the observed standard error crosses $1$~mHa. The trajectory details can also affect the standard error of the whole retained time series, thereby leading to nonuniversal fluctuations in the trend of estimated cost reduction. Such fluctuations are particularly prominent for large and strongly correlated systems. More detailed discussion is provided in Appendix \ref{app:afqmc-statistical-analysis}. It should be noted that despite these potential sources of nonuniversal fluctuations, the observation of overall cost reduction trend with improving trial state quality \(q\) is not affected.

We now turn to more strongly correlated hydrogen systems at 2.0~\AA\ spacing. The energy and cost as functions of the trial state quality are shown in Fig.~\ref{fig:afqmc-results}(b). Due to strong correlation, the HF trial states have much lower quality \(q\) compared to those at $1.4$~\AA\ spacing. In particular, the $q$ value of the HF trial state for H$_{20}$ is only 0.12. Such a baseline actually leaves larger room for improvements from higher-quality trial states. Indeed, increasing the trial state quality $q$ substantially improves the energy accuracies and reduces the estimated costs. The high-quality regime $q \sim 1$ is accessible in H$_6$, where the energy approaches the DMRG reference and the cost reduction is particularly rapid. Furthermore, enlarging the active space in the high-quality regime further improves the results.

The 20,000-determinant cap becomes substantially more restrictive for the larger systems like H$_{16}$ and H$_{20}$. For H$_{20}$, limiting the number of determinants to 20,000 can only reach a quality value $q = 0.51$, which is much lower than in the weakly correlated case. Nevertheless, both systems already show significant energy improvement and over an order of magnitude of cost reduction in their accessible regimes. As in the weakly correlated case, the cost reduction is not monotonic. 

\begin{figure}[t]
\includegraphics[width=\columnwidth]{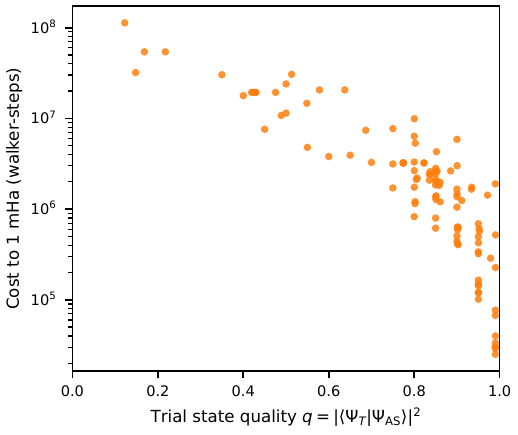}
\caption{Pooled data of estimated cost to a $1$~mHa standard error for all MPSCI
trial states at $1.4$ and $2.0$~\AA. Each point represents the AFQMC propagation with a trial state.}
\label{fig:afqmc-pooled-cost}
\end{figure}

The results of both weakly and strongly correlated systems indicate a common dependence of AFQMC sampling cost on trial state quality, as suggested by the asymptotic scaling (\ref{eq:walker-step-cost}). To observe this overall trend, we collect the estimated costs for all systems, active spaces, and trial states at both spacings in Fig.~\ref{fig:afqmc-pooled-cost}. Despite the differences in correlation strengths and accessible trial state qualities, the estimations broadly follow a systematic cost reduction with increasing trial state quality $q$. In particular, the reduction becomes the most pronounced in the high-quality regime $q\sim1$, where a small improvement in trial state quality can produce a large decrease in the required sampling. Although the high-quality regimes \(q \sim 1\) are inaccessible in large strongly correlated systems under manageable computational cost with classical MSD states, the shared trend suggests that rapid cost reduction should occur similarly in these inaccessible cases. Future experiments on a quantum computer with sufficiently low noise can provide additional validation.

Importantly, the observed benefit does not require the expensive computation of accurate trial state in the full space. From the shared trend of the pooled data, preparing high-quality state in the much smaller active space is enough to achieve desirable energy accuracy and sampling cost. This observation supports QC-AFQMC with accurate quantum trial state preparation as a potentially more efficient and scalable approach toward large strongly correlated systems than classical high-accuracy methods.

\subsection{Classical resource comparison}

\begin{figure}[t]
\includegraphics[width=\columnwidth]{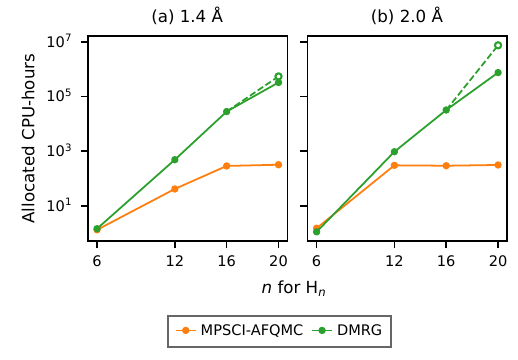}
\caption{Classical resource comparison at (a) $1.4$~\AA\ and (b) $2.0$~\AA\ in CPU-hours. The MPSCI-AFQMC curves show the AFQMC propagation time of the largest trial state in $(n,n)$ under the fixed production time period. Filled DMRG points represent completed runs, while open points and dashed segments for H$_{20}$ indicate projections to incompleted DMRG convergence.}
\label{fig:classical-cpu-hours}
\end{figure}

We have observed that improving trial state quality within an active space can reduce the cost to reach desired statistical uncertainty in full space AFQMC. While this approach supports efficient scalability to large strongly correlated systems, it is useful to understand how the computational cost of AFQMC actually scales with the system size and compares to the classical state-of-the-art methods. To understand these aspects, we compare the allocated CPU-hours of AFQMC to full-space DMRG in Fig.~\ref{fig:classical-cpu-hours}, where we choose the AFQMC computations with the largest $(n,n)$ MPSCI trial states. If AFQMC reaches lower energy than the DMRG energy \(E(D_{\max})\) at maximal bond dimension \(D_{\max}\), we use the accumulated time of converged DMRG for reliable energy extrapolation (Appendix~\ref{app:dmrg-resource-estimates}). Otherwise, we use the accumulated time of DMRG up to the bond dimension that reaches the AFQMC energy. The full-space DMRG cost grows rapidly with system size, where the approximate linear curves indicate exponential growths for both spacings. Meanwhile, the AFQMC propagation costs approximately two to three orders of magnitude fewer CPU hours than full space DMRG for large systems. Note that the CPU hours of AFQMC are restricted by the 20,000-determinant cap of the MSD trial states, leading to a much slower growth with system size than actually using high-quality trial states. On the other hand, the AFQMC propagation is run with fixed walker-step, and the measured time may change if the propagation is chosen to reach a fixed statistical uncertainty instead. Considering that AFQMC reaches comparable or better energy accuracy to full-space DMRG, these savings show that full space AFQMC with correlated active space trial state can attain useful energy accuracy at much lower propagation cost.

\section{Discussion and Conclusion}
\label{sec:discussion_and_conclusion}

Our benchmark has established the evidence that preparing a high-quality trial state in the active space can reduce the required sampling cost for AFQMC propagation. 
For QC-AFQMC, this implies that even if the cost of overlaps, force biases, and local energies remain the same, as long as an accurate trial state can be prepared on the quantum computer, one can still reduce the postprocessing cost by reducing the number of steps needed to converge the energy. We have also observed that  cost reduction becomes more substantial as the trial state approaches the exact state with $q \sim 1$. Partially and fully fault tolerant quantum computers enable quantum state preparation with increasing precision, allowing a systematic cost-accuracy trade-off in QC-AFQMC while targeting problems difficult for classical computers.

Having discussed the benefits of high-quality trial states in QC-AFQMC, future studies should focus on their efficient preparation on the quantum computers. Extensive research on quantum state preparation has proposed many different algorithms that can produce high-quality states \cite{Motta23_11213,Fomichev24_040339,Berry25_020327}. One particularly promising approach is to convert classical MPS to quantum circuits layer-by-layer \cite{Ran20_032310}, where optimization can be applied at the addition of each layer \cite{Rudolph24_015012}. This method provides a systematic way of improving trial state quality through increasing circuit depth. Meanwhile, since the method begins with classical MPS, it naturally extends our benchmark to the hybrid quantum-classical workflow. Due to the exponential bottleneck in classical trial state preparation, our benchmark is unable to access the high-quality regime \(q \sim 1\) of large strongly correlated systems, such as H\(_{16}\) and H\(_{20}\) at \(2.0\)\AA. Nevertheless, the overall trend of our data suggests the potential for rapid cost reduction if quantum trial state preparation can reach this regime. Future QC-AFQMC work with partial or fully fault tolerant quantum computers can supply such high-quality trial states, thereby examining the cost reduction in the high-quality regime of large strongly correlated systems.

In this work, we have provided insights into reducing the sampling cost of AFQMC and QC-AFQMC with better trial state preparation. In practical QC-AFQMC uses, the information of quantum trial states is gathered through fermionic shadow tomography \cite{Zhao21_110504,Wan23_629,Heyraud25_65,Zhao26_033061}. These classical shadow data are then used in the evaluations of overlaps, force bias, and local energy. These individual computations can be very expensive, limiting QC-AFQMC's applicability in large systems, even with a high quality trial state. However, various exciting advancements have been developed recently to reduce the cost of these computations. For instance, the orbital-rotation shadow tomography can significantly reduce the complexity of the algorithm for evaluations of overlaps and related quantities, thereby reducing the classical postprocessing cost \cite{Zhao26_03103}. Meanwhile, neural quantum states can learn the trial state information from the shadow data and replace the shadow-based evaluations in the classical postprocessing with tremendous speedup \cite{Provazza26_08129,Jiang26_08151}. A complete end-to-end experimentation that incorporates these recent advancements can directly probe the scalability of QC-AFQMC toward large strongly correlated systems.

We have performed a comprehensive benchmark of how improving trial state in an active space can enhance the performance of full-space AFQMC. Applying AFQMC on hydrogen chains with trial states of varying quality, we have observed broad improvements in the energy accuracy and significant reduction in the sampling cost to desired statistical accuracy. The strongest sampling cost reductions occur in the high-quality regime, where the trial states have near unit overlap with the active space ground state. Our results support QC-AFQMC as a promising method for scalability toward large strongly correlated systems. With high-quality trial states prepared on the quantum computer, the classical postprocessing can achieve desirable accuracy at much lower cost than classical state-of-the-art methods. Future end-to-end QC-AFQMC experimentation can directly examine the scalability to the large strongly correlated systems beyond the reach of classical framework in this benchmark.

\begin{acknowledgments}
We acknowledge EuroHPC JU for awarding us access to Jupiter at JSC, Germany.
\end{acknowledgments}

\bibliography{Journal_Short_Name,ionq}

\appendix

\section{DMRG calculations}
\label{app:dmrg-calculations}

\subsection{Setup and reference-energy extrapolation}

The full and active space DMRG calculations use the spin-adapted SU(2)
MPS formulation in block2 \cite{Zhai23_234801}. Full-space computations employ site and Hamiltonian parallelization with MPI \cite{Zhai21_224116}, where the former uses \(n / 2\) orbital groups for H\(_{n}\). Meanwhile, active space computations use Hamiltonian parallelization without site parallelization. Shared-memory multi-thread parallelization is also used in both cases. At fixed bond dimension $D$, the sweep convergence tolerance is $2\times10^{-6}$~Ha for the energy change of an opposite-direction sweep pair. A cap of \(100\) sweeps is imposed to keep the computational cost manageable. The bond dimension is incremented by \(100\) progressively, until the energy change between successive bond dimensions falls below $5\times10^{-4}$~Ha.

\begin{figure}[t]
\centering
\includegraphics[width=\columnwidth]{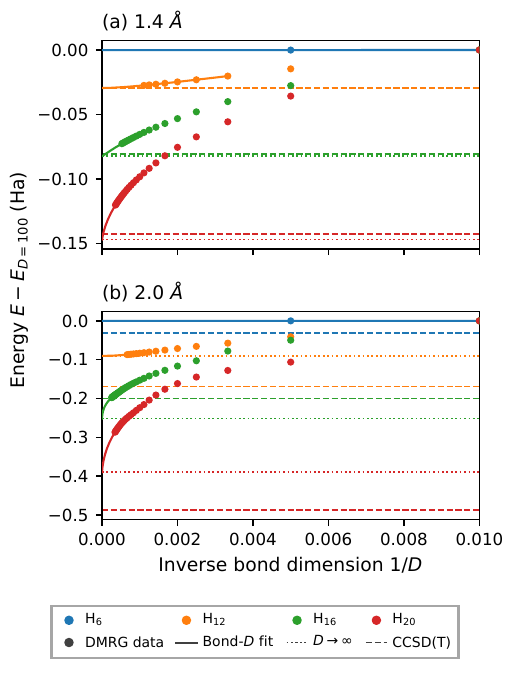}
\caption{Full-space DMRG energy convergence at (a) $1.4$~\AA\ and (b) $2.0$~\AA. Points are computed energies, while solid curves show the high-$D$ fits from the extrapolation formula Eq.~\eqref{eq:dmrg-energy-extrapolation}, except for H$_6$ which uses a linear fit in $1/D$. Dotted lines indicate the fitted $D\to\infty$ energies, and dashed lines represent CCSD(T).}
\label{fig:dmrg-energy-convergence}
\end{figure}

Since a finite bond dimension restricts the Hilbert space of the variational MPS states, converging its sweeps alone does not remove the systematic bond-dimension bias from the exact ground-state energy \cite{Olivares-Amaya15_034102}. To estimate the exact energy \(E_\infty\) in the infinite-bond-dimension limit \(D \rightarrow \infty\), we fit the high-$D$ data to an asymptotic formula of bond-dimension-dependent energy
\begin{equation}
 E(D)=E_\infty+A\exp[-\kappa(\ln D)^2]
 \label{eq:dmrg-energy-extrapolation}
\end{equation}
with positive parameters $A$ and $\kappa$ \cite{Zhai26_04621}. Fig.~\ref{fig:dmrg-energy-convergence} shows the computed energies \(E(D)\) versus bond dimensions \(D\) and their extrapolations \(E_\infty\) to infinite-bond-dimension limit \(D \rightarrow \infty\). The fitting windows for the asymptotic formula \eqref{eq:dmrg-energy-extrapolation} are selected from the convergence analysis of extrapolation results. At $1.4$~\AA, the selected windows are $D=300$--$900$, $1200$--$1900$, and $1900$--$2800$ for H$_{12}$, H$_{16}$, and H$_{20}$. At $2.0$~\AA, we use $1000$--$1500$, $3200$--$3900$, and $2100$--$2900$ for H$_{12}$, H$_{16}$, and H$_{20}$, where $D=2200$ for H$_{20}$ is excluded due to the failure of fixed-$D$ convergence. The resulting extrapolations remain sensitive for the large strongly correlated systems H$_{16}$ and H$_{20}$ at $2.0$~\AA. On the other hand, since H$_6$ converges in two bond dimensions for both spacings, we use a linear $1/D$ fit directly.

As a sanity check, we compare the extrapolated DMRG energy \(E_\infty\) to the coupled cluster singles and doubles with perturbative triples (CCSD(T)) \cite{Raghavachari89_479} in the full molecular orbital space. The CCSD(T) computations are performed with PySCF \cite{Chan18_e1340,Sun20_024109}. Note that CCSD(T) is highly accurate in weakly to moderately correlated systems and becomes unreliable in strongly correlated systems. For the weakly to moderately correlated systems at \(1.4\)~\AA, the extrapolated energy \(E_\infty\) is very close to the CCSD(T) result. Meanwhile, in the strongly correlated systems at \(2.0\)\AA, the CCSD(T) results are unstable and already inaccurate for the smallest system H\(_6\) with near exact DMRG results. This comparison confirms the reliability of determining energy references from our extrapolation of DMRG energy.

For the energy references in Fig.~\ref{fig:afqmc-results} of the main text, we include both the energy values from the infinite-bond-dimension extrapolation \(D \rightarrow \infty\) and the maximal-bond-dimension \(D_{\max}\). The interval in-between represents the sensitivity of energy reference with respect to the extrapolation.

\subsection{Resource estimations}
\label{app:dmrg-resource-estimates}

\begin{figure}[t]
\centering
\includegraphics[width=\columnwidth]{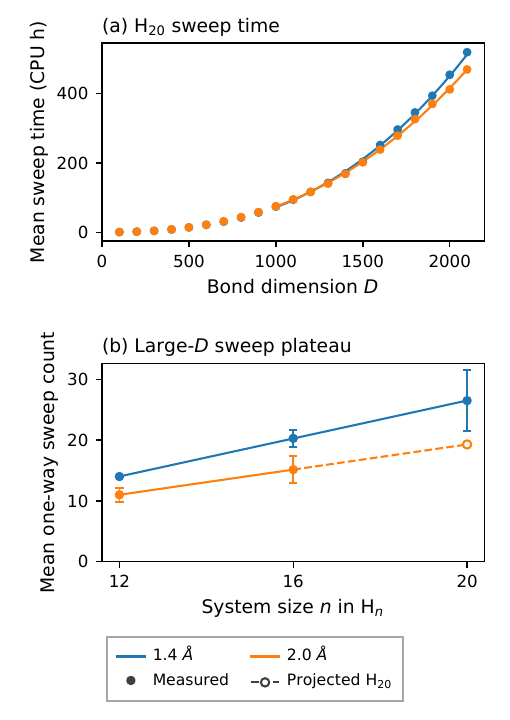}
\caption{Full-space DMRG runtime model. (a) Average one-way sweep CPU time for H$_{20}$, with solid curves showing the high-$D$ power-law fits. (b) Mean one-way sweep count per bond dimension in the large-$D$ plateau, with error bars showing the standard deviation across the selected bond dimensions and solid lines showing linear fits versus system size. The open marker and dashed segment show the H$_{20}$ projection at $2.0$~\AA.}
\label{fig:dmrg-runtime-model}
\end{figure}

The DMRG CPU-hours in Fig.~\ref{fig:classical-cpu-hours} of the main text sum the wall time of each completed bond-dimension sequence multiplied by its assigned CPU core numbers. The computations of H\(_{20}\) have not converged with increasing bond dimensions under manageable computational resource. For more unbiased classical resource comparisons with AFQMC, we estimate their continuation times by the average sweep time at each bond dimension \(\overline{t}_{\mathrm{sweep}}(D)\) and the estimated asymptotic sweep count \(\overline{N}_{\mathrm{sweep}}\)
\begin{equation}
 T_{\mathrm{cont}} \simeq \sum_{D>D_{\max}} \overline{N}_{\mathrm{sweep}} \overline{t}_{\mathrm{sweep}}(D).
 \label{eq:dmrg-continuation-time}
\end{equation}
Here the average sweep time is fitted to a power law \(\overline{t}_{\mathrm{sweep}}(D) = t_{1000}(D/1000)^p\) in bond dimension $D$ over the high-\(D\) data. The power \(p\) is \(2.630\) and \(2.471\) at $1.4$~\AA\ and $2.0$~\AA\, respectively. Meanwhile, the asymptotic sweep count is measured for
H$_{20}$ at $1.4$~\AA\ as \(26.5\) and projected from smaller systems H$_{12}$ and H$_{16}$ at $2.0$~\AA\ as \(19.29\). The estimated bond dimensions for convergence are $D=3200$ and $D=7500$ for \(1.4\)~\AA\ and \(2.0\)\AA, respectively. These analyses are illustrated in Fig.~\ref{fig:dmrg-runtime-model}. Note that the time estimation only accounts for the sweep times, while the checkpoint and setup times are much less and omitted. Due to the involvement of multiple assumptions, these continuation time estimations serve as illustrative estimations instead of rigorous quantifications.

\section{MPSCI trial state construction}
\label{app:mpsci-trial-construction}

Our benchmark for AFQMC extracts the trial states in the MSD form from the MPS ground state obtained by active space DMRG. Since the MSD trial states require the representation in \(S_z\) basis, a basis transformation from SU(2) is performed for the MPS states before determinant extraction. Another necessary transformation considers the orbital ordering, where the orbital indices and fermionic phases are mapped consistently between block2's site-interleaved spin-orbital ordering and the all-$\alpha$-then-all-$\beta$-spin-orbital convention of ipie.

The MSD trial states are selected in series based on their retained CI weights \(W_q\) under the 20,000-determinant cap. Note that this weight is equivalent to the squared-overlap quality of the trial state \(W_q = q\) \eqref{eq:trial state-quality}. If the target quality \(q_t = 0.99\) is available, we select the trial states from the series of the target qualities \(q_t = 0.8, 0.85, 0.9, 0.95, 0.99\). Otherwise, given the highest-quality trial state \(q_{\max}\), we use the series \(q_t = 0.05(k-3), 0.05(k-2), 0.05(k-1), 0.05 k, q_{\max}\), where \(k\) is the maximal integer satisfying \(0.05k < q_{\max}\). Note that the single-determinant trial state is included in the benchmark, which matches the HF state in all cases.

\section{AFQMC statistical analysis and resource estimation}
\label{app:afqmc-statistical-analysis}

\subsection{Population-energy statistics}

The statistical analysis uses the time series of population-energy estimates, where reblocking accounts for temporal correlations \cite{Flyvbjerg89_461}. The first \(50\) blocks of the propagation are recognized as initial equilibration and discarded, leaving \(151\) blocks as the retained time series for energy estimation sampling. The resulting standard error describes uncertainty in the sampled mean energy over the whole retained time series for energy estimation.

\subsection{Standard-error trajectories and the cost estimate}

\begin{figure}[t]
\centering
\includegraphics[width=\columnwidth]{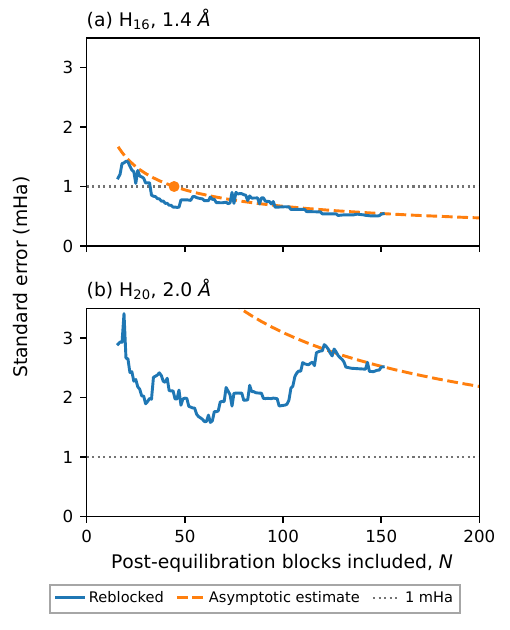}
\caption{Standard-error trajectories for the largest MPSCI trial states in (a) H$_{16}$ with $(16,16)$ trial state at $1.4$~\AA\ ($q\simeq0.972$) and (b) H$_{20}$ with $(20,20)$ trial state at $2.0$~\AA\ ($q\simeq0.513$), both with 20,000 determinants. Blue curves show reblocked errors for prefixes after discarding the first $50$ blocks. Orange dashed curves show the asymptotic estimate \eqref{eq:standard-error-prefix-model}, which is anchored to the final standard error at the end point $N = N_{\mathrm{ret}}$. The dotted horizontal lines mark $1$~mHa. The orange point in (a) marks the estimated target crossing at 1~mHa, which lies outside of the displayed range in (b).}
\label{fig:afqmc-standard-error-trajectories}
\end{figure}

To compare the asymptotic scaling of cost estimation \eqref{eq:asymptotic-standard-error}
to the actual propagation, we compute the reblocked standard error $\epsilon(N)$ using each prefix of \(N\) blocks in the retained time series, starting with $N=16$. Meanwhile, the asymptotic scaling \eqref{eq:asymptotic-standard-error} gives the estimation
\begin{equation}
 \epsilon_{\mathrm{est}}(N) = \epsilon(N_{\mathrm{ret}}) \sqrt{\frac{N_{\mathrm{ret}}}{N}}.
 \label{eq:standard-error-prefix-model}
\end{equation}
For the targeted 1~mHa standard error, the estimated number of blocks
\begin{equation}
 N_{\mathrm{est}} = N_{\mathrm{ret}} \left[\frac{\epsilon(N_{\mathrm{ret}})} {10^{-3}\text{~Ha}}\right]^2
 \label{eq:estimated-blocks-1mha}
\end{equation}
gives the estimated cost \eqref{eq:estimated-cost-1mha} in the main text. Due to stochasticity, the actual standard-error trajectory of a single propagation does not follow the asymptotic estimation \eqref{eq:standard-error-prefix-model} in general. Therefore, the estimated cost to 1~mHa standard error is generally different from the actual point where the standard-error trajectory crosses 1~mHa for the first time.

Fig.~\ref{fig:afqmc-standard-error-trajectories} shows two representative trajectories for the comparison of estimated and actual standard-error trajectories. For H$_{16}$ at $1.4$~\AA, the standard-error trajectory roughly follows the asymptotic scaling \eqref{eq:standard-error-prefix-model}. Therefore, the mismatch between estimated and actual cross points of 1~mHa is small. On the other hand, for H$_{20}$ at $2.0$~\AA, the standard-error trajectory is very different from the asymptotic scaling \eqref{eq:standard-error-prefix-model} in the computed time period. In this case, the estimated cost to 1~mHa standard error may have larger deviations from the asymptotic value. As discussed in the main text, the asymptotic estimate uses a single summary of the whole retained time series and does not resolve its nonuniversal details. Therefore, the estimated costs serves as a useful measures of comparative sampling efficiency instead of a rigorous quantification. Independent repetitions for each trial state may average out the fluctuations due to nonuniversal trajectory details, thereby leading to more universal trend of the estimated cost under improving trial state quality.

\subsection{AFQMC resource estimation}

Our AFQMC computation uses the ipie library \cite{Mahajan22_174111, Malone23_109}, where the 1280 walkers are distributed over 32 MPI parallel tasks. The AFQMC CPU-hours in Fig.~\ref{fig:classical-cpu-hours} correspond to 32 times the wall time of fixed-length production propagation with the largest $(n,n)$ trial states.

\end{document}